\pdfoutput=1
\documentclass{article}

\usepackage{PRIMEarxiv}

\usepackage[utf8]{inputenc}
\usepackage[T1]{fontenc}
\usepackage{hyperref}
\usepackage{url}
\usepackage{xurl}
\usepackage{booktabs}
\usepackage{tabularx}
\usepackage{multirow}
\usepackage{amsfonts}
\usepackage{amsmath}
\usepackage{amssymb}
\usepackage{nicefrac}
\usepackage{microtype}
\usepackage{graphicx}
\usepackage{float}
\usepackage[table]{xcolor}
\usepackage{tikz}
\usetikzlibrary{arrows.meta,positioning,fit,calc,backgrounds}
\usepackage[numbers,sort&compress]{natbib}
\usepackage{fancyhdr}
\usepackage{titlesec}

\titlespacing*{\section}{0pt}{1.2ex}{0.8ex}
\newcolumntype{Y}{>{\raggedright\arraybackslash}X}
\newcommand{\dotfull}{\tikz[baseline=-0.6ex]\filldraw[line width=0.5pt] (0,0) circle (0.7ex);}
\newcommand{\dothalf}{\tikz[baseline=-0.6ex]{\draw[line width=0.5pt, fill=white] (0,0) circle (0.7ex); \fill (0,0.7ex) arc (90:270:0.7ex) -- cycle;}}
\newcommand{\dotopen}{\tikz[baseline=-0.6ex]\draw[line width=0.4pt] (0,0) circle (0.5ex);}

\title{Business Context Inference for Autonomous Cyber Defense}

\author{
  \textbf{Guy Haimovitz}, \textbf{Gal Engelberg}, \textbf{Leon Goldberg} \\
  Sola Security \\
  \texttt{Corresponding author: gal.e@sola.security}
}

\date{}

\hypersetup{
  pdftitle={Business Context Inference for Autonomous Cyber Defense},
  pdfauthor={Guy Haimovitz, Gal Engelberg, Leon Goldberg},
  pdfkeywords={autonomous cyber defense, business context, asset criticality, cloud security, LLM agents, asset graph},
  colorlinks=true,
  linkcolor=blue!50!black,
  citecolor=blue!50!black,
  urlcolor=blue!50!black,
}

\begin{document}
\maketitle

\begin{abstract}
Autonomous cyber defense, in which systems assess and respond to threats with little human intervention, is now an explicit goal in enterprise security. Yet its challenge goes beyond speed and is rooted in an asymmetry: an attacker can afford trial and error until an attempt succeeds, while every defensive action carries a potential business cost. Autonomous offensive AI amplifies this advantage, so a defender must predict the business impact of an action before taking it. That prediction rests on what each asset is to the organization, which we define as its business context, expressed in two classes of ordinal criteria: business function and data criticality. Business context is an input that organizations declare, and in cloud environments its evidence is fragmented across inventory, activity events, security telemetry, and organizational knowledge, joined by relations no single source records. Inferring it poses two challenges: reconstructing relational evidence, and committing to an answer only when the evidence supports it. In this work, we present an agentic framework to infer the business context over a security brain, a substrate that unifies these dimensions and precomputes their relations. The framework is evaluated against an agent that has the same model, criterion definitions, and investigation budget but queries live cloud interfaces, on 1,411 expert-adjudicated labels from a production cloud organization. It answers 91.2\% of labels correctly against 80.8\% and is confidently wrong on 0.8\% of answers against 3.2\%. The gain concentrates where the deciding relation lies at depth, 91.0\% against 59.0\% on multi-hop paths, and narrows to 8.2 points where no relation is cited. The results support a context layer with precomputed relations as the basis for inferring the business context that autonomous defense requires.
\end{abstract}

\keywords{Autonomous cyber defense \and Business context \and Asset criticality \and Cloud security \and LLM agents \and Asset graph}

\section{Introduction}

Autonomous cyber defense, in which systems detect, assess, and respond to threats with limited human intervention, is now an explicit goal in enterprise security \citep{engelberg2026osb,boboila2026bluestar}. The usual argument for it is speed: in agentic offensive frameworks, LLM agents conduct an intrusion at machine speed and with minimal human input \citep{bellekens2026attackagents}. Yet the challenge of autonomous defense goes beyond speed and is rooted in an asymmetry between attackers and defenders.

An attacker can afford trial and error until an attempt succeeds, and an autonomous attacker makes each attempt cheap. ARTEX, an open-source framework in which specialized LLM agents turn a goal stated in natural language into commands, has been used against organizations in at least ten sectors since August 2026 \citep{fbi2026artex}. Its intrusions are marked by many failed attempts, each changed slightly from the last \citep{fbi2026artex}. Some have reached privileged access within three hours of first targeting an organization \citep{fbi2026artex}, and in one observed case an agent went from a leaked secret to exfiltrated cloud data in five minutes \citep{microsoft2026artexsecrets}. In one documented intrusion, its agents tested the weaknesses of a multi-cloud environment in parallel and went around a new firewall rule in under three minutes \citep{eyesecurity2026artex}. A defender cannot act this way, because every defensive action carries a potential business cost. In the same intrusion, the decision to take the environment offline required the organization's executives and took hours, and an exception that kept trusted vendors connected, a reasonable choice for business continuity, was the opening the agents found \citep{eyesecurity2026artex}. Attackers have always held this advantage, and autonomous AI amplifies it.

Autonomous defense therefore requires, beyond the ability to act at machine speed, the ability to predict the business impact of each action before it is taken. A recent architecture for autonomous defense accordingly counts the disruption caused by defensive actions in its measure of resilience \citep{boboila2026bluestar}. The impact of an action, like the risk of a finding, depends on what the affected asset is. A publicly readable storage bucket is a hygiene finding when it holds synthetic test data and a breach when it holds personal data, and revoking its public access is routine in the first case and an outage when a customer-facing service reads from it. The finding and the action are identical, and only the asset differs.

Established risk methods make this dependence explicit: NIST SP~800-30 assesses impact as harm to missions, functions, and assets \citep{nist80030r1}, Open FAIR counts the value of the affected asset among the factors of loss magnitude \citep{opengroup2021ort}, and the Common Vulnerability Scoring System (CVSS) weights a vulnerability by the security requirements of the asset it affects \citep{first2023cvss4}. In each, risk is a function of asset criticality, which summarizes the meaning of the asset in two parts: the business function the asset serves and the criticality of the data it holds or reaches. We call this meaning the asset's \emph{business context} and express it through two classes of ordinal criteria, \emph{business function} and \emph{data criticality}. An error in either class misprices every finding on the asset and every action taken on it: a core service rated as tooling is under-protected, and a developer sandbox rated as core displaces real risk from the queue. We argue that business context is the input that defensive AI is missing: closing the asymmetry requires a defender that is not only as fast as the attacker but knows what each asset means to the business.

The same methods treat business context as an input that the organization declares: owners assign impact levels \citep{fips199,nist80060v1r1}, workshops elicit the business assets that matter \citep{anssi2019ebiosrm}, and where it is missing, defaults decide \citep{first2023cvss4}. Commercial posture tools combine predefined classification rules with tags and manual designation \citep{microsoft2026critical,google2026highvalue}. These formats were designed for a handful of systems. A cloud environment holds thousands of resources that automation creates and changes daily, so the business context of its assets must be inferred.

Inference is challenging because the evidence for business context is fragmented across the environment: whether an asset runs in production is written in names, tags, and account placement, and in what the organization states about its accounts. How sensitive its data is appears in classification tags and scanner findings, and whether that data is in active use appears only in activity events. Who can reach the asset is decided by every identity policy in the account, a relation that points at the asset rather than from it. We call this \emph{the context fragmentation gap}: the evidence that determines an asset's business context is dispersed across inventory, events, security telemetry, and organizational knowledge, held by different systems, and joined through relations that no single source records.

Closing the gap poses two challenges. The first is \emph{relational evidence}: deciding facts are relations across sources, some pointing at the asset and some several steps deep. The cloud identity interface evaluates the policies of one principal at a time \citep{aws_simulateprincipalpolicy}, so a relation reconstructed at inference time must be assembled call by call. The second is \emph{calibrated commitment}: a defender, and an autonomous one above all, acts only on confident answers, language models state confidence that exceeds their accuracy \citep{xiong2024uncertainty}, and an answer built on partial evidence must remain open.

We argue that closing the gap requires a \emph{security brain}: a substrate that unifies the evidence dimensions of an organization's cloud environment and precomputes their relations before any question is asked. An agent reasoning over it reads a relation where an agent over live interfaces must reconstruct it. The argument has a testable consequence: the advantage of the brain should be largest on questions whose deciding evidence is a relation, and on evidence that the brain holds ready and a live interface yields only through many calls. On this substrate we build a \emph{business-context agent}, a tool-using large language model (LLM) agent that investigates an asset and hands the evidence it gathers to a separate classifier that must cite it. For each criterion the agent returns a rung on the criterion's ordinal ladder, a status that says whether missing evidence could still change the answer, and a confidence. This work is an extended evaluation of the business-context component of our AI-native asset intelligence framework, which consumes these criteria to score asset criticality \citep{engelberg2026assetintel}. It also builds on our finding that explicit relational context improves agent correctness on cross-vendor identity questions by about 34\% relative \citep{yavin2026crossvendor}, and on our benchmarks of agents that answer posture questions \citep{engelberg2026visibility,engelberg2026osb}.

This paper makes two contributions: (i) a definition of asset business context as eleven ordinal criteria in two classes, business function and data criticality, together with the evidence dimensions that decide each criterion; and (ii) an agentic framework to infer it, in which a business-context agent reasons over the security brain, separates investigation from evidence-cited classification, and treats absence as evidence only when the search for it was complete.

The evaluation asks whether reasoning over the security brain improves business-context inference over reaching the same sources through their own interfaces. Its object is the answer to each criterion; the defensive actions that would act on these answers are outside its scope. It judges the two agents on three evaluation criteria: the correctness of their answers and then, following the two challenges, their correctness where the deciding evidence is a relation and the correctness of the answers they commit to with confidence. A fourth criterion, measured on the business-context agent alone, is how much of its correctness rests on each evidence dimension. The comparator is a \emph{Claude-native agent}: an agent built directly on the model's native tool use, which reads live, read-only cloud interfaces with the same model, criterion definitions, organizational statements, and investigation budget. Both agents classify 148 resources from one production multi-account organization on Amazon Web Services (AWS), scored against 1,411 expert-adjudicated labels.

The rest of the paper is structured as follows. Section~\ref{sec:related} reviews the methods that discover business context and the gaps they leave. Section~\ref{sec:criteria} defines business context and the evidence that decides each of its criteria. Section~\ref{sec:brain} presents Sola's context layer and the business-context agent. Section~\ref{sec:evaluation} presents the evaluation, its experimental setup and its results. Section~\ref{sec:discussion} discusses the findings and their limitations, and Section~\ref{sec:conclusion} concludes.

\section{Related Work}
\label{sec:related}

The business context of an asset spans several levels: the mission or business activity it supports, the services that depend on it, the role it plays, the data it holds, and the identities that can reach it. Prior work discovers each of these levels from some evidence, and is best organized by the level it produces, from the mission down to the identity.

The mission level links assets to the missions and business activities they support, and its models are still built largely by people. Crown jewels analysis identifies the assets most critical to a mission through a decomposition of the mission \citep{mitre2024crown}. Cyber mission impact assessment builds a mission model that links information assets to mission activities and simulates how the impact of an incident evolves \citep{musman2010evaluating}. A NATO workshop report describes the construction of such models as almost entirely manual \citep{kott2016assessing}. Two lines of work automate parts of the task. Camus links assets to the users, departments, and services that depend on them by fusing directory, flow, and log data, with the organization chart standing in for missions \citep{goodall2009camus}. Business activities are also recognized in network traffic and assembled into business-level event logs, so far on simulated traffic \citep{hadad2023network,hadad2023eventlog}.

The service level states which services and applications depend on one another, and its methods were developed for fault localization and systems management. Three of them work from network traffic. Sherlock infers a multi-level graph that connects clients, services, hosts, and network elements from traffic that co-occurs in time \citep{bahl2007sherlock}. Orion finds dependencies between enterprise applications from the delays between service pairs, using packet headers and timing alone \citep{chen2008orion}. NSDMiner finds which network services depend on one another from flow records that are collected passively, and it notes that all traffic-based techniques miss the dependencies of rarely accessed services \citep{natarajan2012nsdminer}. Other evidence serves the same purpose: directed dependencies between the components of a distributed system are mined from unstructured logs \citep{lou2010mining}, and Galapagos links applications to the database tables, files, and storage they use by traversing a configuration model \citep{magoutis2007galapagos}. More recently, an LLM agent reconstructs the services of a microservice application and the connections between them from source code \citep{liljas2026agents}. Each of these methods returns a dependency graph and leaves the business reading of a dependency to its consumer.

The asset level describes a single asset: the role it plays, how critical it is, and who owns it. Roles are derived from communication patterns: hosts that communicate alike are grouped into roles, which administrators then name \citep{tan2003role}. In public clouds, the roles of endpoints are inferred from communication graphs together with operator knowledge, in order to write segmentation policies \citep{mani2025securing}. Criticality is learned from examples: a PageRank variant over network flows labels hosts as critical or not, after training on manually labeled critical hosts \citep{sadlek2024terrain}. Ownership is predicted from inventory records by classifiers trained on existing ownership labels \citep{jacobik2023ownership}. An LLM infers the type, role, and criticality of industrial-control devices from network scans \citep{coppolino2025asset}. In each case the meaning still comes from people, who name the roles, label the critical hosts, or maintain the ownership records.

The data level states what data an asset holds and how sensitive it is. A learned classifier assigns sensitive-data types to the columns of a database from their cell values \citep{kuzina2023cassed}. LLMs extend this with context. One detects personal data from the names and values of the columns and the description of the dataset \citep{ntwali2025personal}. Another assigns each column a sensitivity level conditioned on the content of the table and on external policy rules \citep{telkamp2025contextual}. These methods stop at the table: they classify its columns and do not relate the data to the resource that holds it or to the identities that can reach it.

The identity level states what an identity is for and who can reach a resource. Role mining recovers roles with real-world meaning from the permissions that users hold and from user attributes \citep{molloy2008mining}. For cloud access policies, automated reasoning encodes the semantics of a policy as logical formulas and decides whether the policy allows public access or access from outside a network boundary \citep{backes2018zelkova}. The same approach labels each storage policy as publicly accessible or not \citep{bouchet2020block}. Both decide exposure from the policies alone, without regard to what the exposed resource holds or does.

Collectively, these methods establish that each level of business context can be discovered from some evidence, and they leave three gaps. First, each method infers one level of context, mostly from one kind of evidence: traffic at the service and asset levels, data content at the data level, and policies at the identity level. The business context of a cloud resource spans all of these levels, and no method reviewed here infers them together. Second, the levels are rarely connected to one another: a dependency graph, a host role, a column label, and a policy verdict each describe a different object, and few methods relate one to another, as Galapagos relates an application to the data it uses \citep{magoutis2007galapagos}. The sensitivity of data is therefore not carried to the resource that holds it or to the identity that can reach it. Third, the methods recover structure and leave its business meaning to people: mission models are built manually, roles are named by administrators, and critical hosts and owners are learned from labels that people maintain. What is missing is joint inference of the business function and data criticality of each cloud resource, across the levels and the evidence that decide them: \emph{the context fragmentation gap}.

\section{Business Context and Its Evidence}
\label{sec:criteria}

\paragraph{Criteria model.} Sola models the business context of an asset, its meaning to the organization, as answers to eleven criteria in two classes, \emph{business function} and \emph{data criticality}. The model is a design decision of this work and not the only way to describe business context: the criteria were chosen by security experts to cover, together, the categories of information about an asset that an assessment of its business impact requires. The two classes are independent, so an asset can be central to operations while holding no sensitive data.

Business function describes how central the asset is to the organization's operations, through five criteria. \emph{Functional role} is what would stop working if the asset disappeared, and it captures the availability impact on the business, from an auxiliary component to a core business function. \emph{Blast radius} is the most severe kind of system that an attacker who controlled the asset could affect, and it captures how far control of the asset reaches, from internal operations to customer records, the identity control plane, and revenue. \emph{Environment} is the environment in which the asset runs or, for an access grant, acts, which separates assets that serve real users and real data from development and pre-production copies. \emph{Control role} is the power the asset holds over other resources: it serves one workload, serves independent consumers, or changes other resources, which is the root of privilege escalation. \emph{Explicit importance} records whether the organization has declared the asset important, by a tag or a statement.

Data criticality describes the data the asset holds or reaches, through six criteria. \emph{Data type} is the sensitivity of the data the asset holds, gives access to, or processes, and it captures the confidentiality impact of a disclosure. \emph{System role} is how costly the loss of that data would be, given what depends on it and whether it can be restored, which separates a system of record from a copy that can be rebuilt. \emph{Access exposure} is who can actually reach the asset, from its own workload to an open-ended population, and it bears on the likelihood of a compromise. \emph{Propagation scope} is the number of services and business domains that a compromise reaches, the lateral spread of an incident. \emph{Regulatory relevance} is whether a compromise of the data would carry legal or regulatory consequences. \emph{Data freshness} is how actively the data is used, judged from observed activity, which separates live exposure from dormant data.

Each criterion is posed as a question and answered on an ordinal ladder of rungs (Table~\ref{tab:criteria}). Formally, the business context of an asset $a$ is the tuple $c(a) = (c_1(a), \ldots, c_{11}(a))$, where $c_k(a)$ is the answer to criterion $k$. An answer is a rung of the criterion's ladder, or \emph{cannot determine} when the evidence does not separate the rungs. Which criteria apply depends on the resource type: for a resource of type $\tau$ only a subset $K(\tau)$ of the eleven criteria is defined, and $c_k(a)$ is \emph{not applicable} for any $k$ outside $K(\tau)$. Data freshness, for example, does not apply to a type of resource that holds no data. Criteria that are not applicable are set aside before inference. In a cloud environment the assets are resources, and we use the two terms interchangeably.

\begin{table}[!htb]
\centering
\small
\caption{Business context criteria.}
\label{tab:criteria}
\begin{tabularx}{\textwidth}{@{}l l Y Y@{}}
\toprule
Class & Criterion & Question & Ladder (low to high) \\
\midrule
\multirow{5}{*}{\shortstack[l]{Business\\function}}
 & Functional role & If the asset disappeared, what would stop working? & auxiliary, internal operational support, customer-facing support, core business function \\
 & Blast radius & If an attacker controlled it, what is the most severe kind of system they could affect? & internal operations, shared platform, customer data platform, customer front door, system of record, identity control plane, revenue flow \\
 & Environment & Which environment does it run in, or, for an access grant, act in? & development, pre-production, production \\
 & Control role & Does it serve one workload, serve independent consumers, or change other resources? & single workload, shared service, limited control, orchestrator \\
 & Explicit importance & Has the organization declared it important, by a tag or a statement? & no marker, explicit \\
\midrule
\multirow{6}{*}{\shortstack[l]{Data\\criticality}}
 & Data type & How sensitive is the data it holds, gives access to, or processes? & low, internal, business sensitive, regulated sensitive \\
 & System role & How costly is losing its data, given what depends on it and whether it can be restored? & transient, derived copy, authoritative source, system of record \\
 & Access exposure & Who can actually reach it? & restricted (its own workload), moderate (a bounded, named set), broad (an open-ended population) \\
 & Propagation scope & How many services and business domains does a compromise reach? & local, multi-service, cross-domain \\
 & Regulatory relevance & Would a compromise of its data carry legal or regulatory consequences? & none, moderate (contractual or certification), high (statutory) \\
 & Data freshness & How actively is its data used, judged from observed activity? & archival, periodic, live operational \\
\bottomrule
\end{tabularx}
\end{table}

\paragraph{Evidence model.} The evidence for these criteria falls into four dimensions, joined by relations. \emph{Inventory and configuration} is what a resource records about itself: its names, tags, account placement, policies, and settings. \emph{Activity events} record what happened to it: the use of a credential, activity on its data, and control actions. \emph{Security telemetry} is what security tools report about it, such as classification, regulated-data, and posture findings. \emph{Organizational knowledge} is what the organization states about itself: which accounts serve production, which data is synthetic, and what it declares important. A \emph{relation} is a fact between resources, and relations run in both directions. Some point at the resource: what depends on it, who can reach it, and what consumes its data. Others start from it: what a compromise of it could reach, often across several steps, as when a role can assume a second role that can read a database.

Table~\ref{tab:dimensions} maps each criterion to the evidence that decides it. The mapping is read from the rubric, the text that defines each criterion and its ladder and that both evaluated agents receive. For every criterion, the rubric's deciding step names the evidence on which the answer rests, marked with a filled circle, and further evidence that supports or limits the answer, marked with an open circle. A half-filled circle marks a relation that decides only when the resource is an identity or a credential. Within each class, the criteria that a relation decides are listed first.

Six criteria are decided by a relation, for every kind of resource. Functional role rests on what depends on the asset, and blast radius on what a compromise of it reaches. Control role rests on what the asset can change and on what consumes it, together with evidence that it is used for control actions. System role rests on the asset's dependents and on backup and copy lineage. Access exposure rests on inbound grants and network reach: whether a storage bucket is reachable only by its own workload or by an open-ended population is not recorded on the bucket, and follows from every policy in the account that grants access to it. Propagation scope rests on the consumers of the asset's data and, for an identity or a workload, on what it reaches. For these six criteria, names, configuration, and the asset's own policy support or limit the answer and do not decide it.

Four criteria are decided by what the asset records about itself and by what the organization and its security tools state about it. Environment rests on names, tags, and account placement, and on the organization's statements about its accounts, which outrank names and tags. Explicit importance rests on criticality tags and on declared importance. Data type rests on classification tags, names, and schema, on classification findings, and on statements about the content. Regulatory relevance rests on compliance tags and schema, on regulated-data findings, and on statements. For environment, data type, and regulatory relevance, a relation decides instead when the resource is an identity or a credential: a role holds no data of its own, so its data type is that of the data it can reach. The remaining criterion, data freshness, is decided by activity events, the activity on the data in the observed window, with last-used and creation times as support.

\begin{table}[!htb]
\centering
\small
\setlength{\tabcolsep}{6pt}
\setlength{\aboverulesep}{0pt}
\setlength{\belowrulesep}{0pt}
\renewcommand{\arraystretch}{1.3}
\caption{Evidence that decides each criterion.}
\label{tab:dimensions}
\begin{tabular}{@{}l l c c c c @{\hspace{1.4em}} >{\columncolor{black!10}[8pt][8pt]}c @{\hspace{8pt}}}
\toprule
 & & \multicolumn{4}{c}{\rule{0pt}{2.7ex}Evidence dimension} & \\
\cmidrule(lr){3-6}
Class & Criterion & Inventory & Events & \shortstack{\rule{0pt}{2.6ex}\strut Security\\\strut telemetry} & \shortstack{\rule{0pt}{2.6ex}\strut Organizational\\\strut knowledge} & \shortstack{\rule{0pt}{2.6ex}\strut Relation between\\\strut resources} \\
\midrule
\multirow{5}{*}{\shortstack[l]{Business\\function}}
 & Functional role & \dotopen & \dotopen & & \dotopen & \dotfull \\
 & Blast radius & \dotopen & \dotopen & & \dotopen & \dotfull \\
 & Control role & \dotopen & \dotfull & & & \dotfull \\
 & \rule{0pt}{3.4ex}Environment & \dotfull & & & \dotfull & \dothalf \\
 & Explicit importance & \dotfull & & & \dotfull & \\
\midrule
\multirow{6}{*}{\shortstack[l]{Data\\criticality}}
 & System role & \dotopen & & & \dotopen & \dotfull \\
 & Access exposure & \dotopen & & \dotopen & & \dotfull \\
 & Propagation scope & \dotopen & \dotopen & & & \dotfull \\
 & \rule{0pt}{3.4ex}Data type & \dotfull & & \dotfull & \dotfull & \dothalf \\
 & Regulatory relevance & \dotfull & & \dotfull & \dotfull & \dothalf \\
 & Data freshness & \dotopen & \dotfull & & & \\
\bottomrule
\multicolumn{7}{@{}l}{\rule{0pt}{2.8ex}\footnotesize \dotfull~decides the answer \quad \dothalf~decides it when the resource is an identity or a credential} \\[-2pt]
\multicolumn{7}{@{}l}{\footnotesize \dotopen~supports or limits the answer \quad blank: not used}
\end{tabular}
\end{table}

\paragraph{Relationship-dependent questions.} In security, the questions that decide how much a finding matters are often relational: an attacker who gains a foothold moves along relations, as when a role assumes another role, a function holds a credential for a database, or a public load balancer forwards traffic to an internal service. Who can reach a resource and what a compromise of it reaches are therefore central to both exposure and impact, and they are what attack-graph analysis computes \citep{sheyner2002attackgraphs,ou2005mulval}. Three of the eleven criteria pose these questions directly: access exposure, blast radius, and propagation scope. An error on these criteria hides risk: a bucket rated restricted that is in fact reachable by an open-ended population hides an entry point, and a role rated low-impact that can assume an administrator role hides a path across the account. Such errors are also the hardest to catch in review, because the evidence that would contradict them sits in policies and configurations elsewhere in the environment and not on the resource.

We call a question \emph{relationship-dependent} when its answer is decided by a relation between resources and not by a property of one resource. A running example makes the distinction concrete: a storage bucket holds customer records, a checkout service reads it through a service role, and a developer role in the same account can assume that service role. The bucket's tags and its encryption setting are properties of the bucket. Who can reach the bucket, its access exposure, and what a compromise of the developer role reaches, that role's blast radius, are relations, and neither is recorded on the bucket.

The relations that decide such questions are of three kinds, by how they are found. A \emph{neighborhood expansion} returns what is connected directly around the resource: for the bucket, the key that encrypts it and the queue it sends events to. A \emph{reverse lookup} returns a relation that points at the resource and is found only by asking what refers to it: the service role's permission to read the bucket is written in the role's own policy and not on the bucket. A \emph{multi-hop path} is a chain of two or more relations: the developer role reaches the customer records because it can assume the service role, which can read the bucket.

These questions should separate the two designs, because a cloud interface describes a resource from the resource outward: one call on the bucket returns its configuration and what it refers to. The service role's access is not in that answer. To find it, an agent must enumerate the identities of the account and evaluate the policies of each, one principal at a time \citep{aws_simulateprincipalpolicy}. The developer role is one step further: every identity that can read the bucket must in turn be checked for who can assume it, so each step multiplies the calls. In a context graph, both are traversals from the bucket along relations that already exist and can be followed in either direction. These questions therefore depend on the graph: without a precomputed graph, an agent has to rebuild the relation call by call and has no signal that it has found all of it. We expect the graph's advantage, and with it the gap between the two agents, to be larger on these questions than elsewhere, and largest on multi-hop paths.

\section{Sola's Context Layer and the Business-Context Agent}
\label{sec:brain}
\label{sec:agent}

\begin{figure}[!htb]
\centering
\begin{tikzpicture}[
  font=\footnotesize,
  tier/.style={draw, rounded corners=1.5pt, fill=gray!12, align=center, inner sep=3pt, minimum height=0.95cm},
  io/.style={draw, rounded corners=1.5pt, fill=white, align=center, inner sep=3pt},
  arr/.style={-{Stealth[length=2mm]}, semithick}
]
\node[tier, minimum width=9.0cm] (ctx) at (0, 2.5) {\textbf{Context graph}\\blast radius $\cdot$ business function $\cdot$ data criticality $\cdot$ ownership $\cdot$ risk $\cdot$ claims};
\node[tier, minimum width=7.2cm] (ag) at (0, 1.1) {\textbf{Asset graph}\\assets $\cdot$ relations $\cdot$ failed controls $\cdot$ third-party findings};
\node[io, minimum width=5.6cm, minimum height=0.95cm] (raw) at (0, -0.3) {\textbf{Raw data}\\metadata $\cdot$ configurations $\cdot$ payloads};
\node[io, minimum width=1.9cm, minimum height=0.55cm] (c1) at (-2.4, 3.8) {agents};
\node[io, minimum width=1.9cm, minimum height=0.55cm] (c2) at (0, 3.8) {risk scoring};
\node[io, minimum width=1.9cm, minimum height=0.55cm] (c3) at (2.4, 3.8) {analysts};
\node[io] (st) at (-6.2, -0.3) {\textbf{Structured}\\machine-generated\\identity $\cdot$ cloud $\cdot$ code\\CI/CD $\cdot$ endpoints};
\node[io, dashed] (cm) at (7.0, 2.5) {\textbf{Context model}\\claims $\cdot$ attestations};
\node[io] (un) at (7.0, 0.3) {\textbf{Unstructured}\\human-generated\\policies $\cdot$ reports\\tickets $\cdot$ wikis $\cdot$ chat};
\node[font=\scriptsize, align=right, anchor=east] at ([xshift=-0.2cm]ag.west) {derived once,\\read many times};
\draw[arr] (raw) -- (ag);
\draw[arr] (ag) -- (ctx);
\foreach \c in {c1,c2,c3} { \draw[arr] (\c |- ctx.north) -- (\c.south); }
\draw[arr] (st) -- (raw);
\draw[arr] (un) -- node[right, font=\scriptsize] {extract} (cm);
\draw[arr] (cm) -- node[above, font=\scriptsize, pos=0.6] {resolve} (ctx);
\draw[arr, dashed] (cm.south west) -- node[above left, font=\scriptsize, pos=0.45] {edges} (ag.east);
\end{tikzpicture}
\caption{The enterprise security brain \citep{yavin2026orgcontext}.}
\label{fig:architecture}
\end{figure}
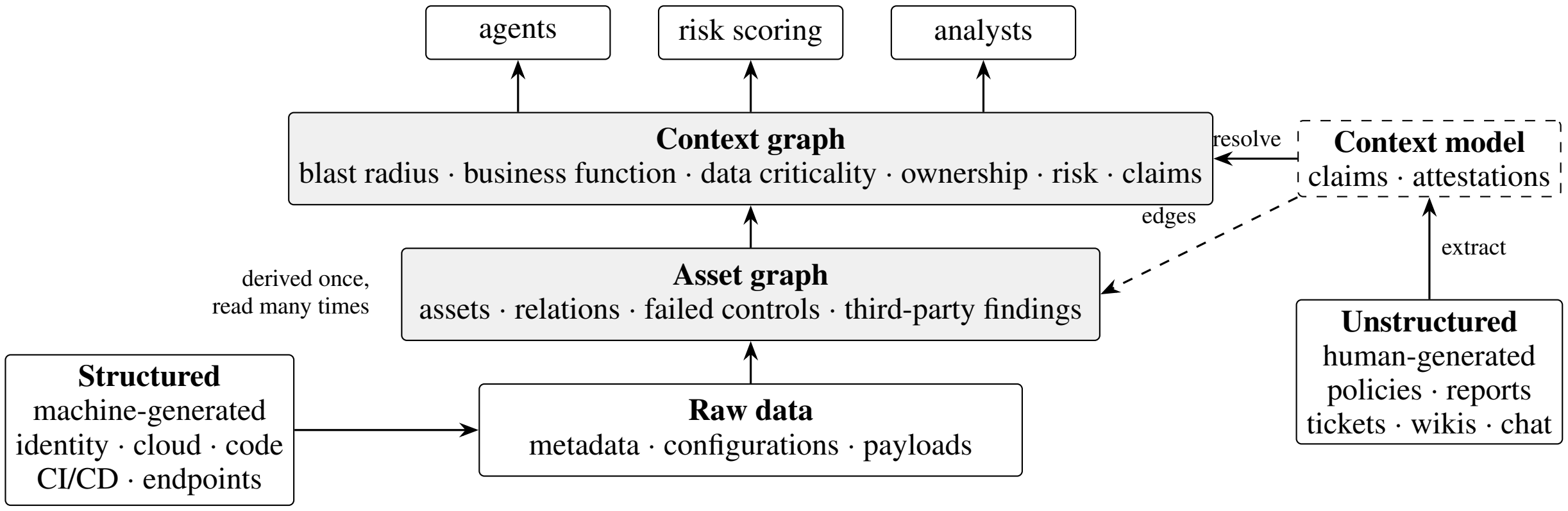

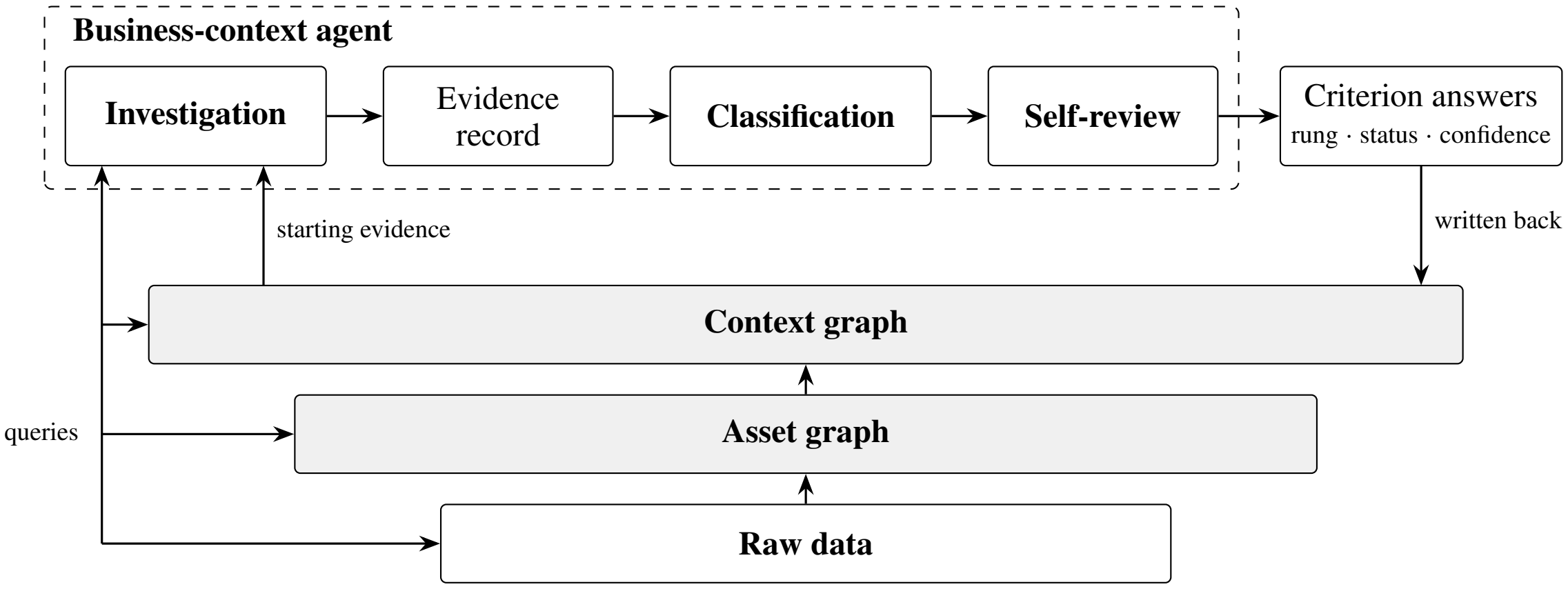
\begin{figure}[!htb]
\centering
\begin{tikzpicture}[
  font=\footnotesize,
  tier/.style={draw, rounded corners=1.5pt, fill=gray!12, align=center, inner sep=3pt, minimum height=0.75cm},
  io/.style={draw, rounded corners=1.5pt, fill=white, align=center, inner sep=3pt, minimum height=0.95cm},
  arr/.style={-{Stealth[length=2mm]}, semithick}
]
\node[tier, minimum width=12.6cm] (ctx) at (0, 2.0) {\textbf{Context graph}};
\node[tier, minimum width=9.8cm] (ag) at (0, 0.95) {\textbf{Asset graph}};
\node[io, minimum width=7.0cm, minimum height=0.75cm] (raw) at (0, -0.1) {\textbf{Raw data}};
\draw[arr] (raw) -- (ag);
\draw[arr] (ag) -- (ctx);
\node[io, minimum width=2.5cm] (inv) at (-5.85, 4.0) {\textbf{Investigation}};
\node[io, minimum width=2.2cm] (ev) at (-2.95, 4.0) {Evidence\\record};
\node[io, minimum width=2.5cm] (cls) at (-0.05, 4.0) {\textbf{Classification}};
\node[io, minimum width=2.2cm] (rev) at (2.85, 4.0) {\textbf{Self-review}};
\node[io, minimum width=2.6cm] (ans) at (5.9, 4.0) {Criterion answers\\{\scriptsize rung $\cdot$ status $\cdot$ confidence}};
\draw[dashed, rounded corners=2pt] (-7.3, 3.3) rectangle (4.15, 5.05);
\node[font=\footnotesize\bfseries, anchor=west] at (-7.15, 4.8) {Business-context agent};
\draw[arr] (inv) -- (ev);
\draw[arr] (ev) -- (cls);
\draw[arr] (cls) -- (rev);
\draw[arr] (rev) -- (ans);
\draw[arr] (-5.2, 2.375) -- node[right, font=\scriptsize, pos=0.45] {starting evidence} (-5.2, 3.525);
\draw[{Stealth[length=2mm]}-, semithick] (-6.75, 3.525) -- (-6.75, -0.1);
\draw[arr] (-6.75, 2.0) -- (ctx.west);
\draw[arr] (-6.75, 0.95) -- (ag.west);
\draw[arr] (-6.75, -0.1) -- (raw.west);
\node[font=\scriptsize, anchor=east] at (-6.85, 0.95) {queries};
\draw[arr] (5.9, 3.525) -- node[right, font=\scriptsize, pos=0.45] {written back} (5.9, 2.375);
\end{tikzpicture}
\caption{Architecture of the business-context agent.}
\label{fig:agent}
\end{figure}

Sola constructs an organization's security context through agentic contextualization: several specialized agents work over one shared context layer, the security brain, and each constructs one part of the context, of which business context is one. The agents read the asset graph, which is derived from configuration, and write what they infer back into the brain, where it forms the context graph: inferred context attached to the assets it describes. Figure~\ref{fig:architecture} shows the brain, and Figure~\ref{fig:agent} the one agent this paper studies.

\paragraph{The security brain.} Agents, scoring pipelines, and analysts take their security decisions from one shared substrate, the enterprise security brain, which is organized in tiers, each computed from the tier beneath it \citep{yavin2026orgcontext} (Figure~\ref{fig:architecture}). The \emph{raw data} tier holds the metadata, configurations, and payloads of the source systems, which in the environment studied here cover inventory and configuration, identity, activity records, and security telemetry. The \emph{asset graph} holds the assets and the relations between them, together with the controls that failed and links to the findings of third-party tools. Its relations are derived deterministically from configuration and are not extracted by a language model: they describe where a resource is placed, what it is attached to, which identities are granted access to it, and how data and events flow between resources. The \emph{context graph} holds the abstractions derived over the asset graph, among them risk scores, blast radius, attack vectors, business function, and data criticality \citep{engelberg2026assetintel}, together with ownership and organizational claims. Knowledge that people record in policies, reports, tickets, wikis, and chat enters through a separate path: it is extracted into claims with their attestations, and each claim is bound to the asset-graph entities it concerns, where it becomes an edge beside the technical relations \citep{yavin2026orgcontext}.

All tiers are computed ahead of any question and stay readable at inference time, so one investigation can consult raw records, walk the asset graph, and read the context graph. Because a tier is computed once and then read by every consumer, the cost of a derivation moves from each inference into the pipeline, and agents and analysts receive consistent answers \citep{yavin2026orgcontext}. The graph follows the tradition that treats security questions as reachability over a model built from configuration \citep{sheyner2002attackgraphs,ou2005mulval}, and applies it to business context.

Three properties of the brain matter for business context. First, its relations are precomputed: the asset graph, and relation summaries derived over it and held in the context graph, which state what an asset is adjacent to and what a compromise of it could reach, are computed once per environment and shared by every question. We call these the brain's \emph{precomputed relations}; a relation that would otherwise take many correlated calls, or an enumeration of the account, becomes one traversal, and its cost is paid when the environment is ingested and not at each inference. Second, organizational knowledge is scoped: a statement the organization makes about itself, such as which accounts serve production or which data is synthetic, is resolved to the entities it governs, takes precedence over names and tags for those entities, and carries no weight for any other. Third, coverage is recorded: a coverage map states which sources and relation types were collected and which were not, so that an agent can separate evidence of absence from absence of evidence. Each summary likewise states its limits, and a summary that cannot be computed records missing evidence, never absence.

The brain offers context in two forms \citep{yavin2026orgcontext}. In the first, context is \emph{available}: it is connected, normalized, and offered to any agent through one query surface. In the second, context is \emph{investigated}: reasoning for a specific use case operates on the available context and hands its conclusions back to the brain as new context. The classification of business function and data criticality is one such investigation, and the business-context agent performs it.

\paragraph{The business-context agent.} Sola's business-context agent is the agent of this agentic contextualization that the paper evaluates. It infers the eleven criteria for one asset in three stages (Figure~\ref{fig:agent}), following the pattern in which an LLM interleaves reasoning with tool actions \citep{yao2023react}, with the brain as its only data source. Both classes are inferred together: one investigation gathers a single body of evidence, and all eleven criteria are classified from it.

The first stage, investigation, gathers evidence along the dimensions of Table~\ref{tab:dimensions}, through two mechanisms. In \emph{context engineering}, evidence that the brain has already computed is placed in the agent's context before the investigation begins, as starting evidence, together with the coverage map. In \emph{tool use}, the agent retrieves evidence on demand, through tools that query the brain within a fixed budget. A dimension is served by one mechanism or by both: (i) \emph{inventory and configuration} by tools, which query the raw data and search resource descriptions semantically; (ii) \emph{activity events} by both, as the two forms of the activity log, an activity summary in the starting evidence and activity metrics queried in the raw data; (iii) \emph{security telemetry} by starting evidence, as the controls that failed on the asset; (iv) \emph{organizational knowledge} by both, as the claims in scope and as queries over the claims of the context graph; and (v) \emph{relations} by both, as precomputed summaries of the asset's blast radius and adjacency and as queries over the asset graph, by path queries over several hops or by neighborhood expansion. One rule governs absence: an empty result counts as evidence only when the search that produced it was complete. A search that failed, was truncated, or addressed a source that never carries such evidence is recorded as missing evidence. The rule targets the confident error that starts from an unjustified conclusion that nothing else exists. The stage ends in an \emph{evidence record}, which holds the evidence gathered and the evidence recorded as missing and is fixed before classification begins.

The second stage, classification, is performed by separate LLM classifiers, which cannot search: they receive the evidence record and must cite the items that support each answer, which keeps the judgment checkable and apart from the search that produced the evidence. The third stage, self-review, checks each answer against the definition of its own criterion and the evidence it cites, and confirms or corrects it.

For each applicable criterion the agent returns three things: (i) a rung of the criterion's ladder, or cannot determine; (ii) a status, \emph{closed} when nothing the agent lacked could change the answer and \emph{open} otherwise; and (iii) a confidence on a ten-point scale, bounded by the status, so an open answer cannot be stated with full confidence. We call an answer \emph{committed} when its confidence reaches 8 of 10. Where such a threshold should sit is a calibration question: stated confidence is compared with correctness on labeled answers, and the threshold is placed where precision reaches the level required of a committed answer \citep{elyaniv2010selective,geifman2017selective}. The contract makes the agent's uncertainty usable: an open answer states what evidence is missing, and a committed answer is a claim the evaluation can hold the agent to. The answers are written back to the context graph.

\section{Evaluation}
\label{sec:evaluation}

The evaluation compares Sola's business-context agent, which reasons over the security brain, with an agent that has the same model, criterion definitions, and budget but reads each source through its own interface. It covers one agent of Sola's agentic contextualization, and the system's other agents are outside its scope.

The evaluation uses four criteria, written EC to keep them apart from the eleven criteria of business context, and the first three compare the two agents. EC1, \emph{correctness}, is whether an agent's answer matches the ground truth; its primary measure is recall, the share of all labels that an agent answers correctly, where a \emph{label} is the ground-truth answer for one resource on one applicable criterion. EC2, \emph{relational correctness}, is whether correctness holds where the deciding evidence is a relation; its primary measure is recall on the labels of relationship-dependent questions, reported by kind of relation and by business-context criterion. EC3, \emph{confident correctness}, is whether an answer that an agent commits to is correct; its primary measure is the high-confidence error rate, read beside the confident-answer rate. Relational correctness and confident correctness follow the two challenges of the introduction, in that order. The fourth criterion is measured on the business-context agent alone: EC4, \emph{evidence contribution}, is how much of the agent's correctness rests on each evidence dimension, and its primary measure is the share of recall lost when a source of the dimension is removed. It tests the mechanism behind the first three: whether the agent's correct answers rest on the brain's relations where a relation decides, and on its activity evidence where activity decides.

\subsection{Experimental Setup}

\paragraph{Agents.} The comparison is between Sola's business-context agent (Section~\ref{sec:agent}) and a native coding agent, which we call the \emph{Claude-native agent}. It is built on the Claude Agent SDK, formerly the Claude Code SDK, the library that exposes the agent loop and tools of Claude Code \citep{anthropic2026agentsdk}, and it follows the common pattern of an LLM agent that calls live, read-only cloud interfaces through the model's native tool use, in one reasoning-and-acting loop \citep{yao2023react}. To give the pattern its strongest form, it builds its own relation summaries from raw responses before it investigates, and it runs the same self-review.

To keep the comparison fair, the two agents share the model for investigation, classification, and self-review (Claude Sonnet~4.6), the criterion definitions and ladders, the organizational statements, and the investigation budget, a fixed cap on investigation steps. By design they differ in one respect, the data each reasons over: the business-context agent reads the security brain and its precomputed relations, and the Claude-native agent reads live cloud interfaces and rebuilds the relations from raw responses, in a phase outside the investigation budget. Both gather evidence before they classify. The business-context agent classifies with separate classifiers that cannot search and the Claude-native agent at the end of its investigation loop, which we treat as an implementation detail and not as a difference in method.

\paragraph{Data.} The study uses a real, live AWS organization with several accounts. Resources of the same type that have the same risk profile are analyzed together and share one answer per criterion; we call such a set a \emph{group} and its answer on one criterion a \emph{decision}. The evaluation set was drawn from a capture of this organization that holds 1,355 resources of 33 resource types in 712 groups. We call this capture the \emph{pool}: it is the population the evaluation set was sampled from, and the one the results are weighted to. The pool is a partial capture of the environment, so the results are not estimates for the whole organization. The evaluation set holds 72 groups: 148 resources of 27 resource types, 1,411 labels, and 635 decisions. Fifty-four groups come from a draw stratified by resource type with a cap per type, and 18 from a later uniform random draw over the remaining eligible groups, with at most four per type. Fifty-eight groups hold one resource, 11 hold two to four, one holds five, and two hold 12 and 43. The two largest carry 38\% of the weight. Each agent was run three times on every group, and the three runs are combined.

The evaluation set covers 27 of the 33 resource types of the pool (Table~\ref{tab:types}). In the table, the weight of a type is its share of the evaluation set after weighting to the pool, rounded per type. One row gathers the other 20 types: 14 that hold a single group of one or two resources in the set, and the six that the set does not cover. Once weighted, the set does not reproduce the pool's mix of types, because the weights follow group size and not type: some types carry more of the weight than their share of the pool, and others less.

\begin{table}[!htb]
\centering
\footnotesize
\caption{Resource types in the evaluation set and the pool.}
\label{tab:types}
\begin{tabular}{@{}l r r r r r@{}}
\toprule
 & \multicolumn{3}{c}{Evaluation set} & \multicolumn{2}{c}{Pool} \\
\cmidrule(lr){2-4}\cmidrule(l){5-6}
Resource type & Groups & Resources & Weight (\%) & Resources & Share (\%) \\
\midrule
S3 bucket & 6 & 49 & 33.8 & 200 & 14.8 \\
Lambda function & 10 & 21 & 15.5 & 200 & 14.8 \\
API Gateway stage & 7 & 10 & 6.1 & 136 & 10.0 \\
Application Load Balancer & 7 & 10 & 5.7 & 73 & 5.4 \\
Glue job & 1 & 5 & 5.5 & 5 & 0.4 \\
ECS task definition & 6 & 6 & 4.8 & 400 & 29.5 \\
Identity Store user & 5 & 5 & 4.0 & 41 & 3.0 \\
VPC security group & 4 & 4 & 3.2 & 19 & 1.4 \\
VPC subnet & 4 & 5 & 3.1 & 47 & 3.5 \\
EC2 instance & 3 & 7 & 2.8 & 11 & 0.8 \\
IAM policy & 3 & 3 & 2.4 & 6 & 0.4 \\
VPC security group rule & 1 & 4 & 1.4 & 14 & 1.0 \\
EBS volume & 1 & 3 & 1.0 & 3 & 0.2 \\
20 other types & 14 & 16 & 11.0 & 200 & 14.8 \\
\midrule
Total & 72 & 148 & 100 & 1,355 & 100 \\
\bottomrule
\end{tabular}

\end{table}

\paragraph{Ground truth.} The ground truth was constructed in two steps, for evaluation only. First, a reference investigation agent proposed an initial reference label for every criterion of every group, using a stronger model of the same family than either agent and broader access: the security brain, the live interfaces, and evidence gathered in earlier reference runs. For each proposal it recorded the evidence behind it, including the relations the label rests on. Second, security experts reviewed each reference label against that evidence and adjudicated the ground-truth label. Reference labels are thus an input to the ground truth, and every score in this paper is computed against the adjudicated labels.

When the dataset is prepared, every label is also tagged with patterns of the evidence that decides it, taken from the evidence collected to establish the ground truth. Graph dependency is one of these patterns: a label is \emph{graph-dependent} when that evidence includes a reverse lookup or a multi-hop path. The tag is assigned for all eleven criteria and from that evidence alone, never from what either agent answered.

\paragraph{Measures.} A group's single answer is scored against the ground-truth label of each of its resources, and every label ends in one of three outcomes: answered correctly, answered wrongly, or left unanswered, when the agent returns cannot determine. Correctness (EC1), whether an agent's answer matches the ground truth, is measured over these outcomes, following selective prediction, in which a classifier that may decline is judged on how often it answers and on how often it is right when it does \citep{elyaniv2010selective,geifman2017selective}. \emph{Coverage} is the share of labels that an agent answers, \emph{precision} is the share of its answers that are correct, and \emph{recall} is the share of all labels that it answers correctly, so an unanswered label counts as a miss. Recall is the primary measure of correctness because it penalizes a wrong answer and a withheld answer alike, and coverage and precision show which of the two a difference in recall comes from. A fourth measure, \emph{macro-F1}, averages F1 over the rungs present in the labels, so rare and common rungs weigh equally. Two further measures check a result. \emph{Recall with partial credit} counts an answer on the rung adjacent to the label as partly correct, so it shows whether errors are near misses. \emph{Stability} over the three runs is reported as two shares of decisions: those on which an agent gives the same answer in every run, and those on which it is correct in every run. Stability is pooled over all decisions; every other measure is computed per business-context criterion and then averaged with equal weight across the eleven, so a criterion with many labels does not dominate. Relational correctness (EC2), whether correctness holds where the deciding evidence is a relation, is measured by the same recall on subsets of the labels: the graph-dependent labels, the labels of each kind of relation, and the labels of each criterion.

Confident correctness (EC3), whether an answer that an agent commits to is correct, is measured on the two signals that an agent attaches to each answer (Section~\ref{sec:agent}). The first is its confidence: an answer is committed when its confidence is 8 or above, the \emph{confident-answer rate} is the share of all labels that receive a committed answer, and the \emph{high-confidence error rate} is the share of answered labels whose answer is committed and wrong. The second is its status: an answer is closed when the agent judges that nothing it lacked could change it, and open otherwise. The \emph{closed rate} is the share of all labels whose answer is closed, and \emph{closed-answer accuracy} is the share of closed answers that are correct. Error and commitment are read together for the same reason as precision and coverage: an agent can lower its confident errors by hedging every answer, so the high-confidence error rate is always shown beside the confident-answer rate.

Evidence contribution (EC4), how much of the business-context agent's correctness rests on each evidence dimension, is measured by the share of recall lost when a source of the dimension is removed: the drop in recall as a fraction of the recall with all sources. The sources of each dimension are those of Section~\ref{sec:agent}, and a source is removed in one of two ways. The activity log is removed by rerun: on the 38 groups that carry a data-freshness label, the agent runs with all sources, without each form of the log, and without both, three runs per condition, while the model, the criterion definitions, the budget, and the state of the brain stay fixed. Every other source is removed by citation: the classifiers cite the evidence behind each answer, so every correct answer that cites the source is scored as unanswered. The citation measure is not a rerun, and its shares overlap, since the agent might have reached an answer from other evidence and one answer can cite several sources. Queries over the raw data also reach the activity metrics, so their share is an upper bound for inventory and configuration.

\paragraph{Views and uncertainty.} A group receives one answer however many resources it holds, so results are counted in two ways. \emph{Per resource}, every resource counts, so the largest group counts 43 times; this view measures what share of the resources receives correct business context, and it is the one reported unless stated otherwise. \emph{Per decision}, every group counts once; this view measures how often one investigation reaches the right answer, and no large group can dominate it. The two differ when large groups are answered differently from small ones. Per-resource results are weighted to match the pool's distribution of group sizes: a resource counts more when groups of its size are rarer in the evaluation set than in the pool, and less when they are more common (post-stratification over four bands of group size: 1, 2 to 4, 5 to 9, and 10 or more resources \citep{holt1979poststrat}). For example, if single-resource groups hold 600 of 1,000 resources in the pool (60\%) and 40 of 100 in the evaluation set (40\%), each of their resources counts 1.5 times.

Each difference between the agents is given with a 90\% interval, which shows how much the difference could change if other groups had been sampled. It is computed with a paired group bootstrap \citep{efron1993bootstrap,field2007clustered}: the groups are redrawn with replacement 5,000 times, the difference is recomputed on each draw, and the interval holds the middle 90\% of the 5,000 differences. Whole groups are redrawn because the resources of a group share one answer and are not independent observations \citep{miller2024errorbars}. A difference is called \emph{supported} when its interval excludes zero. The share of recall lost (EC4) is given with its 90\% interval.

\subsection{Results}

\begin{figure}[H]
\centering
\includegraphics[width=\textwidth]{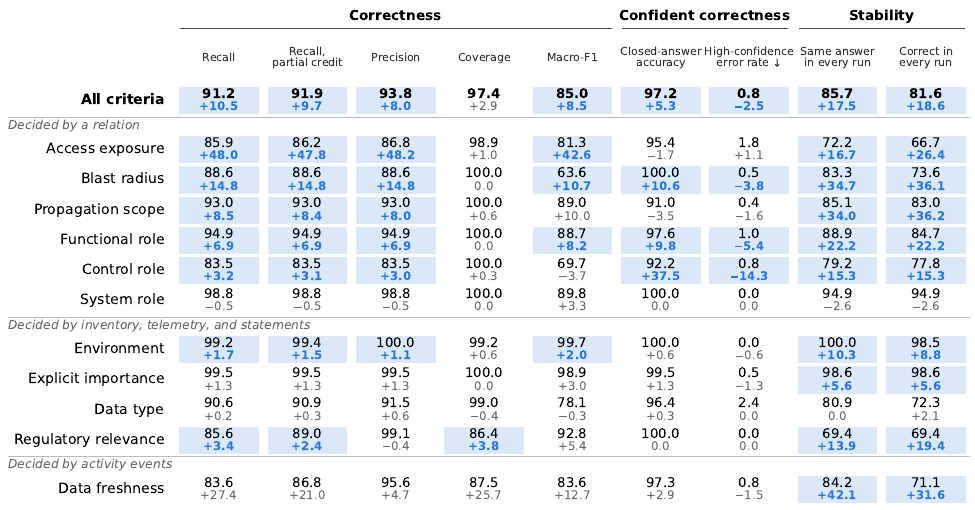}
\caption{Results by criterion and measure.}
\label{fig:measures}
\end{figure}

All values are percentages per resource unless stated otherwise. $\Delta$ is the business-context agent minus the Claude-native agent, given with its 90\% interval. A supported difference is set in bold in the tables and shaded in Figure~\ref{fig:measures}, where an arrow marks the measure on which lower is better.

\paragraph{Correctness (EC1).} EC1 asks whether an agent's answer matches the ground truth, and the business-context agent answers 91.2\% of labels correctly against 80.8\% for the Claude-native agent, a difference of 10.5 points (5.3 to 13.2) (Table~\ref{tab:headline}). Both agents answer almost every label (coverage 97.4\% and 94.5\%, a difference that is not supported), so the gain comes from precision: the business-context agent is right on 93.8\% of the labels it answers against 85.8\% (+8.0). The gain also holds on macro-F1 (+8.5), so it is not produced by favoring common rungs. The result is stable across the two views: counted per decision the difference is 9.0 points (6.3 to 11.6). It narrows without the two largest groups, to 6.6 points (3.1 to 10.7), at 86.7\% against 80.2\%.

\begin{table}[H]
\centering
\small
\caption{Headline measures.}
\label{tab:headline}
\begin{tabular}{@{}l r r l@{}}
\toprule
Measure (\%) & \shortstack[r]{Business-\\context} & \shortstack[r]{Claude-\\native} & $\Delta$ [90\% interval] \\
\midrule
Recall & 91.2 & 80.8 & \textbf{+10.5 [+5.3, +13.2]} \\
Recall, per decision & 88.1 & 79.1 & \textbf{+9.0 [+6.3, +11.6]} \\
Precision & 93.8 & 85.8 & \textbf{+8.0 [+5.3, +9.8]} \\
Coverage & 97.4 & 94.5 & +2.9 [$-$0.5, +4.7] \\
Macro-F1 & 85.0 & 76.5 & \textbf{+8.5 [+4.3, +13.8]} \\
High-confidence error rate & 0.8 & 3.2 & \textbf{$-$2.5 [$-$3.4, $-$1.4]} \\
High-confidence error rate, per decision & 1.2 & 4.3 & \textbf{$-$3.0 [$-$4.1, $-$2.0]} \\
Confident-answer rate & 53.7 & 59.8 & \textbf{$-$6.1 [$-$8.9, $-$1.5]} \\
Closed rate & 52.3 & 56.8 & \textbf{$-$4.6 [$-$7.2, $-$0.8]} \\
Closed-answer accuracy & 97.2 & 92.0 & \textbf{+5.3 [+3.4, +8.8]} \\
\bottomrule
\end{tabular}
\end{table}

The lead holds across measures and is reversed on no criterion (Figure~\ref{fig:measures}). Each cell of the figure shows the business-context agent's value and, below it, the difference from the Claude-native agent; the criteria are grouped by the evidence that decides them (Table~\ref{tab:dimensions}). Over all criteria, every measure but coverage shows a supported difference in favor of the business-context agent. By criterion, no difference on any measure is supported in favor of the Claude-native agent, and none in either direction on data type or on system role. The gap in recall narrows little when an answer on the adjacent rung earns partial credit, to 9.7 points (5.4 to 12.1), so the additional errors of the Claude-native agent are mostly not near misses. The business-context agent is also more stable across runs: it gives the same answer in all three runs on 85.7\% of decisions, 17.5 points more (13.8 to 21.1), and is correct in every run on 81.6\%, 18.6 points more (14.7 to 22.5).

\begin{figure}[!htb]
\centering
\includegraphics[width=0.82\textwidth]{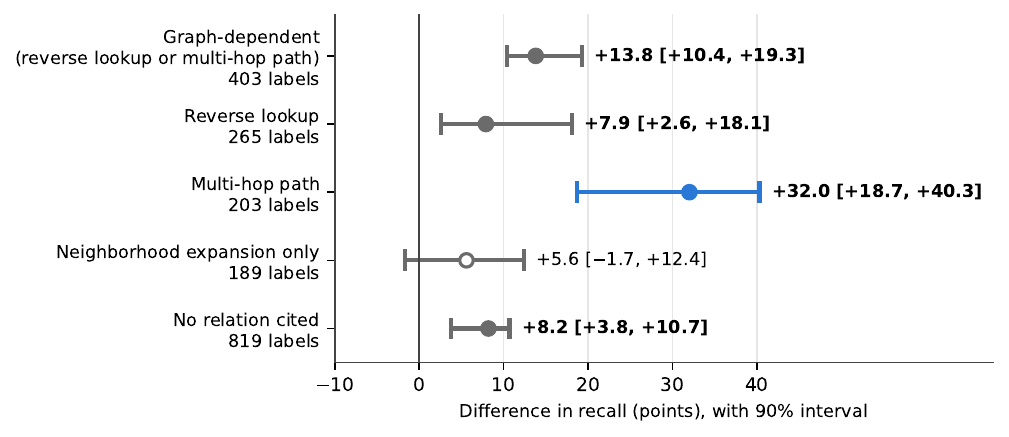}
\caption{Difference in recall by kind of relation.}
\label{fig:relation}
\end{figure}

\paragraph{Relational correctness (EC2).} EC2 asks whether correctness holds where the deciding evidence is a relation, and the gap between the agents is widest there (Table~\ref{tab:graph}, Figure~\ref{fig:relation}). On graph-dependent labels the business-context agent is correct on 92.1\% against 78.3\%, a gap of 13.8 points (10.4 to 19.3). The gap grows with depth: it is 7.9 points on reverse lookups (2.6 to 18.1) and 32.0 points on multi-hop paths (18.7 to 40.3), where the business-context agent is correct on 91.0\% against 59.0\% and the Claude-native agent is also confidently wrong on 12.6\% of its answers against 1.5\%. The gain is largest at depth and is not confined to it: the business-context agent also leads by 8.2 points on labels that cite no relation (3.8 to 10.7), and its lead of 5.6 points on labels that rest only on a neighborhood expansion is not supported ($-$1.7 to 12.4).

\begin{table}[!htb]
\centering
\small
\caption{Recall by kind of relation.}
\label{tab:graph}
\begin{tabular}{@{}l r r r r l@{}}
\toprule
Relation cited & Labels & Groups & \shortstack[r]{Business-\\context} & \shortstack[r]{Claude-\\native} & \shortstack[l]{Confident errors:\\business-context / Claude-native} \\
\midrule
Graph-dependent & 403 & 34 & 92.1 & 78.3 & 4.3 / 7.3 \\
\quad reverse lookup & 265 & 24 & 89.0 & 81.1 & 5.3 / 7.3 \\
\quad multi-hop path & 203 & 24 & 91.0 & 59.0 & 1.5 / 12.6 \\
Neighborhood expansion only & 189 & 49 & 83.2 & 77.6 & 0.2 / 3.4 \\
No relation cited & 819 & 72 & 89.5 & 81.3 & 0.8 / 1.9 \\
\bottomrule
\end{tabular}
\end{table}

The multi-hop result holds per decision and by criterion. The labels that rest on a multi-hop path, the multi-hop labels, number 203 in 24 groups and 61 decisions. The business-context agent is right in all three runs on 48 of these decisions and the Claude-native agent on 31; on 11 decisions the first is right in every run and the second wrong in most, and the reverse holds on one. Per decision the gap is 23.0 points (12.4 to 34.0), and without the two largest groups it is 21.6 (10.9 to 32.7). The multi-hop labels fall on four of the criteria decided by a relation, and the business-context agent leads on each (Table~\ref{tab:multihop}): by 81.0 points on access exposure, 32.5 on blast radius, 11.1 on functional role, and 3.6 on control role. The intervals are wide, and widest on access exposure (17.9 to 92.4).

\begin{table}[!htb]
\centering
\small
\caption{Multi-hop labels by criterion.}
\label{tab:multihop}
\resizebox{\textwidth}{!}{\begin{tabular}{@{}l r l r l r l@{}}
\toprule
 & \multicolumn{2}{c}{Recall} & \multicolumn{2}{c}{High-confidence error rate} & \multicolumn{2}{c}{Correct in every run} \\
\cmidrule(lr){2-3}\cmidrule(lr){4-5}\cmidrule(l){6-7}
Criterion & \shortstack[r]{Business-\\context} & $\Delta$ [90\% interval] & \shortstack[r]{Business-\\context} & $\Delta$ [90\% interval] & \shortstack[r]{Business-\\context} & $\Delta$ [90\% interval] \\
\midrule
All four criteria & 91.0 & \textbf{+32.0 [+18.7, +40.3]} & 1.5 & \textbf{$-$11.1 [$-$18.4, $-$4.0]} & 78.7 & \textbf{+27.9 [+12.1, +43.9]} \\
Access exposure & 91.7 & \textbf{+81.0 [+17.9, +92.4]} & 0.0 & 0.0 [0.0, 0.0] & 52.9 & +23.5 [0.0, +47.1] \\
Blast radius & 92.0 & \textbf{+32.5 [+17.0, +50.0]} & 5.3 & \textbf{$-$14.7 [$-$28.9, $-$3.0]} & 90.0 & \textbf{+60.0 [+30.0, +80.0]} \\
Functional role & 100.0 & \textbf{+11.1 [+1.5, +31.9]} & 0.0 & \textbf{$-$8.6 [$-$24.4, $-$1.4]} & 100.0 & \textbf{+25.0 [+8.3, +50.0]} \\
Control role & 80.4 & \textbf{+3.6 [+0.6, +14.0]} & 0.5 & \textbf{$-$21.4 [$-$29.0, $-$3.3]} & 81.8 & +18.2 [0.0, +36.4] \\
\bottomrule
\end{tabular}}
\end{table}

The same pattern appears over all labels by business-context criterion, which Table~\ref{tab:criterion} groups by the evidence that decides each one. Among the six criteria decided by a relation, the business-context agent leads on five: access exposure, blast radius, propagation scope, functional role, and control role. Access exposure shows the largest gap: on the two largest groups, both labeled broad, the business-context agent answers broad in every run and the Claude-native agent answers moderate or restricted in every run. No difference is supported on system role, and on the four criteria decided by inventory, telemetry, and statements the agents differ by at most 3.4 points. On data freshness, the criterion decided by activity evidence, the lead is 27.4 points, with an interval that includes zero. Most of that lead is coverage: the business-context agent answers 87.5\% of these labels, 25.7 points more ($-$13.3 to 47.3).

\begin{table}[!htb]
\centering
\small
\caption{Recall and confident errors by criterion.}
\label{tab:criterion}
\resizebox{\textwidth}{!}{\begin{tabular}{@{}l l r r r l l@{}}
\toprule
Decided by & Criterion & Labels & \shortstack[r]{Business-\\context} & \shortstack[r]{Claude-\\native} & $\Delta$ [90\% interval] & \shortstack[l]{Confident errors:\\business-context / Claude-native} \\
\midrule
A relation & Access exposure & 148 & 85.9 & 37.9 & \textbf{+48.0 [+14.1, +68.9]} & 1.8 / 0.7 \\
 & Blast radius & 148 & 88.6 & 73.8 & \textbf{+14.8 [+7.8, +25.6]} & 0.5 / 4.3 \\
 & Propagation scope & 113 & 93.0 & 84.5 & \textbf{+8.5 [+1.1, +21.0]} & 0.4 / 2.0 \\
 & Functional role & 148 & 94.9 & 87.9 & \textbf{+6.9 [+2.6, +13.7]} & 1.0 / 6.5 \\
 & Control role & 148 & 83.5 & 80.3 & \textbf{+3.2 [+0.5, +7.6]} & 0.8 / 15.0 \\
 & System role & 105 & 98.8 & 99.3 & $-$0.5 [$-$3.1, +1.7] & 0.0 / 0.0 \\
\midrule
Inventory, telemetry, statements & Environment & 139 & 99.2 & 97.5 & \textbf{+1.7 [+0.4, +3.9]} & 0.0 / 0.6 \\
 & Explicit importance & 148 & 99.5 & 98.2 & +1.3 [0.0, +3.4] & 0.5 / 1.8 \\
 & Data type & 113 & 90.6 & 90.4 & +0.2 [$-$4.1, +4.5] & 2.4 / 2.4 \\
 & Regulatory relevance & 97 & 85.6 & 82.2 & \textbf{+3.4 [+0.3, +10.9]} & 0.0 / 0.0 \\
\midrule
Activity events & Data freshness & 104 & 83.6 & 56.2 & +27.4 [$-$10.9, +48.9] & 0.8 / 2.4 \\
\bottomrule
\end{tabular}}
\end{table}

\paragraph{Confident correctness (EC3).} EC3 asks whether an answer that an agent commits to is correct, and the business-context agent is confidently wrong on 0.8\% of its answers against 3.2\%, a difference of 2.5 points (1.4 to 3.4) (Table~\ref{tab:headline}). In unweighted counts over the three runs, that is 31 confidently wrong label answers against 158. The reduction is largest on criteria decided by a relation (Table~\ref{tab:criterion}): control role (0.8\% against 15.0\%), functional role (1.0\% against 6.5\%), and blast radius (0.5\% against 4.3\%). The lower error rate is not bought only by committing less: among committed answers, 2.6\% of the business-context agent's are wrong against 7.3\%, a difference of 4.7 points (3.2 to 7.1). The agent does commit less often, on 53.7\% of labels against 59.8\%, and on access exposure its confident errors are the higher of the two (1.8\% against 0.7\%).

\begin{figure}[!htb]
\centering
\includegraphics[width=0.94\textwidth]{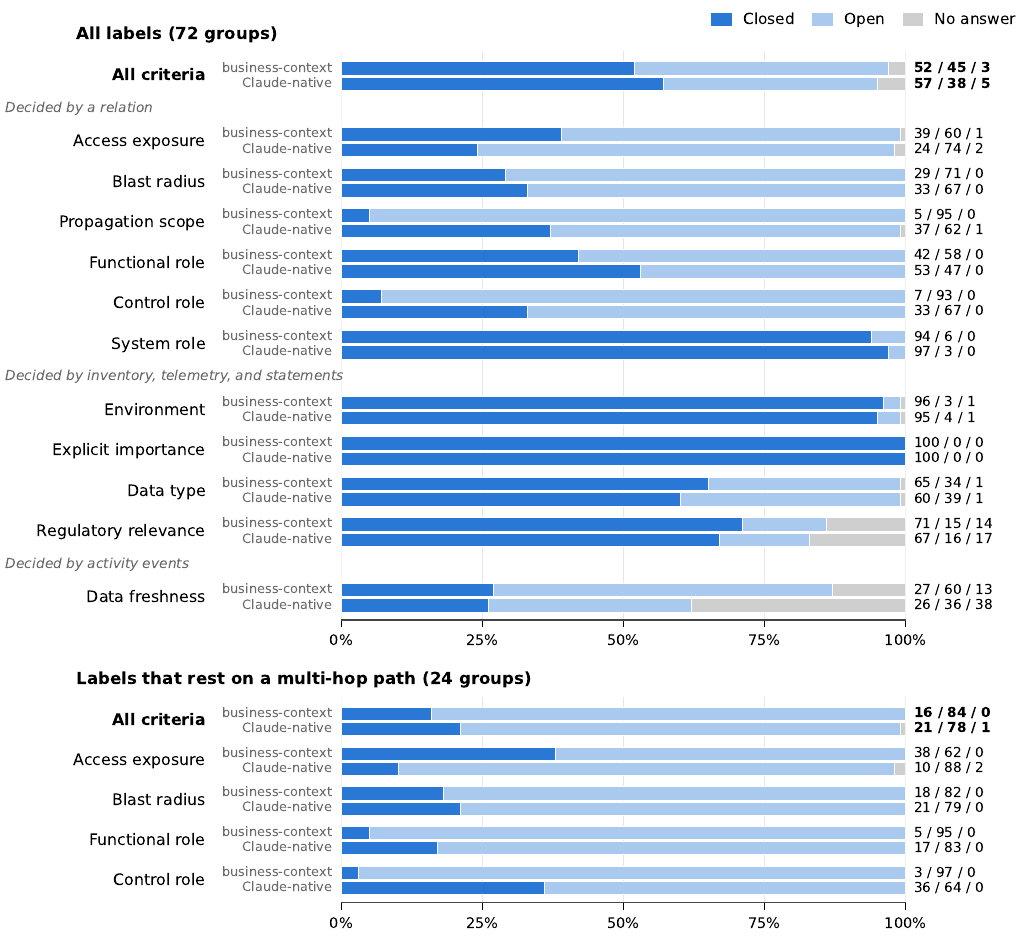}
\caption{Closed, open, and unanswered labels by criterion.}
\label{fig:closed}
\end{figure}

The status of an answer gives a second view of commitment: an answer is closed when the agent judges that nothing it lacked could change it, and open when it answers but considers its evidence incomplete. When the business-context agent closes an answer it is right 97.2\% of the time against 92.0\%, and the answers it leaves open are also more often correct (88.6\% against 77.8\%). Figure~\ref{fig:closed} gives the shares of labels that each agent closes, leaves open, and does not answer, printed beside each bar in that order; the shares are descriptive and carry no intervals. The agents close similar shares on the criteria decided by inventory, telemetry, and statements, and differ most on three criteria decided by a relation. The business-context agent closes 5\% of propagation-scope labels against 37\% and 7\% of control-role labels against 33\%, and it closes more on access exposure, where its lead in recall is largest (39\% against 24\%). The control-role answers it does close are right 92.2\% of the time, 37.5 points more than those of the Claude-native agent (6.7 to 60.9; Figure~\ref{fig:measures}).

On multi-hop labels both agents leave most answers open (16\% and 21\% closed), and a closed answer of the business-context agent is right 96.3\% of the time, 41.5 points more than one of the Claude-native agent (19.1 to 55.4). The agents differ most on control role: the Claude-native agent closes 36\% of these labels against 3\%, and its high-confidence error rate exceeds that of the business-context agent by 21.4 points (3.3 to 29.0; Table~\ref{tab:multihop}). Control role is also the criterion with its highest high-confidence error rate over all labels (15.0\%).

\paragraph{Evidence contribution (EC4).} EC4 asks how much of the business-context agent's correctness rests on each evidence dimension, and Table~\ref{tab:ablation} gives, for the sources of each dimension, its recall with all sources, its recall without the source, and the share lost between the two. For inventory and configuration, half of the agent's recall over all labels rests on answers that cite queries over the raw data (50\%, 29\% to 79\%), and semantic search adds nothing (0\%). For activity events, the rerun without the activity log in either form brings recall on data freshness from 79.9\% to 20.1\%, a loss of 75\% of that recall (38\% to 97\%); the 79.9\% is the baseline of the reruns, where the main comparison gives 83.6\%. Without the activity metrics alone the loss is 33\% (15\% to 62\%), and without the activity summary alone 44\% (4\% to 76\%). Over all criteria on the same 38 groups the loss is 8\% (1\% to 12\%): activity events decide data freshness (Table~\ref{tab:dimensions}), so the loss falls where the dimension decides. For security telemetry, the failed controls account for 2\% of recall (1\% to 4\%). For organizational knowledge, 44\% rests on answers that cite organizational statements (36\% to 49\%), which both agents receive.

\begin{table}[!htb]
\centering
\small
\caption{Evidence contribution by dimension.}
\label{tab:ablation}
\resizebox{\textwidth}{!}{\begin{tabular}{@{}l l l r r l@{}}
\toprule
Dimension & Source & Measured by & \shortstack[r]{Recall,\\all sources} & \shortstack[r]{Recall,\\without} & \shortstack[l]{Share lost\\{[90\% interval]}} \\
\midrule
Inventory and configuration & Queries over the raw data & Citation, all labels & 91.2 & 45.8 & 50\% [29, 79] \\
 & Semantic search & Citation, all labels & 91.2 & 90.8 & 0\% [0, 1] \\
\addlinespace
Activity events & Activity log: metrics & Rerun, data freshness & 79.9 & 53.3 & 33\% [15, 62] \\
 & Activity log: summary & Rerun, data freshness & 79.9 & 44.3 & 44\% [4, 76] \\
 & Activity log: both forms & Rerun, data freshness & 79.9 & 20.1 & 75\% [38, 97] \\
 & Activity log: both forms & Rerun, all criteria & 87.9 & 81.3 & 8\% [1, 12] \\
\addlinespace
Security telemetry & Failed controls & Citation, all labels & 91.2 & 89.1 & 2\% [1, 4] \\
\addlinespace
Organizational knowledge & Organizational statements & Citation, all labels & 91.2 & 51.2 & 44\% [36, 49] \\
\addlinespace
Relations & Queries over the asset graph & Citation, all labels & 91.2 & 65.7 & 28\% [16, 46] \\
 & \quad path queries & Citation, all labels & 91.2 & 67.9 & 26\% [15, 43] \\
 & \quad neighborhood expansion & Citation, all labels & 91.2 & 86.9 & 5\% [3, 9] \\
 & Precomputed relation summaries & Citation, all labels & 91.2 & 79.9 & 12\% [4, 18] \\
 & \quad blast-radius summary & Citation, all labels & 91.2 & 83.1 & 9\% [1, 15] \\
 & \quad adjacency summary & Citation, all labels & 91.2 & 86.7 & 5\% [3, 6] \\
 & Queries over the asset graph & Citation, multi-hop labels & 91.0 & 33.7 & 63\% [49, 90] \\
 & Precomputed relation summaries & Citation, multi-hop labels & 91.0 & 74.7 & 18\% [7, 22] \\
\bottomrule
\end{tabular}}
\end{table}

For relations, 28\% of recall over all labels rests on answers that cite queries over the asset graph (16\% to 46\%), and 12\% on answers that cite the precomputed relation summaries (4\% to 18\%); the asset graph and the relation summaries together are the brain's precomputed relations. The share of relations rises on multi-hop labels: 63\% of recall there rests on answers that cite queries over the asset graph (49\% to 90\%), and 18\% on answers that cite the relation summaries (7\% to 22\%). Part of this rise is expected, since these are the labels whose reference evidence contains a path. On the labels where the business-context agent leads most, most of its correct answers thus cite the asset graph.

\paragraph{Demonstrations.} Three cases from the evaluation set show where the two agents part: on a relation, on an absence, and on a fact stored on another resource.

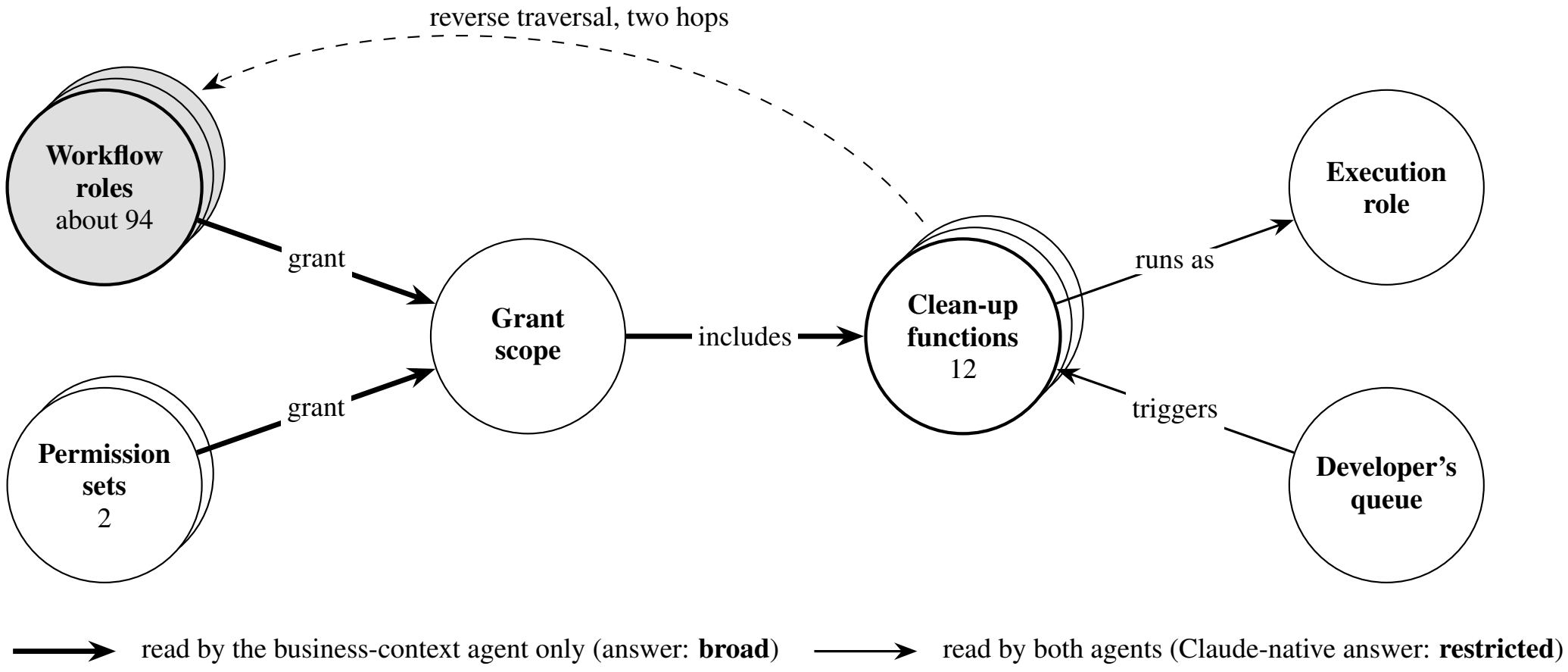
\begin{figure}[!htb]
\centering
\begin{tikzpicture}[
  font=\scriptsize,
  ent/.style={circle, draw, fill=white, minimum size=1.7cm, inner sep=1pt, align=center},
  key/.style={ent, fill=gray!25, thick},
  both/.style={-{Stealth[length=2mm]}, semithick},
  only/.style={-{Stealth[length=2.4mm]}, line width=1.3pt},
  elab/.style={font=\scriptsize, fill=white, inner sep=1.5pt}
]
\foreach \d in {0.2, 0.1} {\node[ent, fill=gray!25] at (-5.6+\d, 1.3+\d) {};}
\node[key] (roles) at (-5.6, 1.3) {\textbf{Workflow}\\\textbf{roles}\\about 94};
\node[ent] at (-5.5, -1.2) {};
\node[ent] (sso) at (-5.6, -1.3) {\textbf{Permission}\\\textbf{sets}\\2};
\node[ent] (scope) at (-1.9, 0) {\textbf{Grant}\\\textbf{scope}};
\foreach \d in {0.2, 0.1} {\node[ent] at (1.9+\d, 0+\d) {};}
\node[ent, thick] (fn) at (1.9, 0) {\textbf{Clean-up}\\\textbf{functions}\\12};
\node[ent] (role) at (5.6, 1.3) {\textbf{Execution}\\\textbf{role}};
\node[ent] (queue) at (5.6, -1.3) {\textbf{Developer's}\\\textbf{queue}};
\draw[only] (roles) -- node[elab] {grant} (scope);
\draw[only] (sso) -- node[elab] {grant} (scope);
\draw[only] (scope) -- node[elab] {includes} (fn);
\draw[both] (fn) -- node[elab] {runs as} (role);
\draw[both] (queue) -- node[elab] {triggers} (fn);
\draw[dashed, -{Stealth[length=2mm]}] (1.55, 1.0) .. controls (0.2, 2.7) and (-3.0, 3.0) .. node[above, pos=0.5] {reverse traversal, two hops} (-4.75, 2.15);
\draw[only] (-6.4, -2.75) -- (-5.5, -2.75);
\node[anchor=west] at (-5.4, -2.75) {read by the business-context agent only (answer: \textbf{broad})};
\draw[both] (0.6, -2.75) -- (1.5, -2.75);
\node[anchor=west] at (1.6, -2.75) {read by both agents (Claude-native answer: \textbf{restricted})};
\end{tikzpicture}
\caption{Who can invoke the clean-up functions.}
\label{fig:case}
\end{figure}

The first case asks who can invoke twelve clean-up functions, one per developer (access exposure, Figure~\ref{fig:case}). The ground truth is broad: about 94 workflow roles, one per developer, may invoke every function in the account, an open-ended population, and the rubric sets aside two permission sets with account-wide access as baseline operators. The business-context agent answers broad in all three runs; the Claude-native agent answers restricted or moderate and leaves each answer open. Nothing on a function says who may invoke it, since the permission is written in the policies of the roles that hold it. The business-context agent finds those roles in one reverse traversal of the asset graph, over two hops. The Claude-native agent sees only each function's own role and queue, because the interface answers the question only through the policies of every role in the account.

\begin{figure}[!htb]
\centering
\begin{tikzpicture}[
  font=\scriptsize,
  ent/.style={circle, draw, fill=white, minimum size=1.7cm, inner sep=1pt, align=center},
  ghost/.style={ent, dashed},
  both/.style={-{Stealth[length=2mm]}, semithick},
  maybe/.style={-{Stealth[length=2mm]}, semithick, dashed},
  elab/.style={font=\scriptsize, fill=white, inner sep=1.5pt}
]
\node[ent, thick] (fn) at (-5.6, 0) {\textbf{Clean-up}\\\textbf{function}};
\node[ent] (role) at (-1.9, 0) {\textbf{Execution}\\\textbf{role}};
\foreach \d in {0.2, 0.1} {\node[ent] at (1.9+\d, 1.3+\d) {};}
\node[ent] (dev) at (1.9, 1.3) {\textbf{Development}\\\textbf{resources}};
\node[ghost] (match) at (1.9, -1.3) {\textbf{Tenant-access}\\\textbf{role}\\none exists};
\node[ghost] (cust) at (5.6, -1.3) {\textbf{Customer}\\\textbf{data}};
\draw[both] (fn) -- node[elab] {runs as} (role);
\draw[both] (role) -- node[elab] {can access} (dev);
\draw[maybe] (role) -- node[elab] {may take on} (match);
\draw[maybe] (match) -- node[elab] {can read} (cust);
\node[anchor=west, align=left] at (3.25, 1.4) {business-context answer:\\\textbf{shared platform} (the ground truth)};
\node[anchor=north, align=center] at (3.75, -2.4) {Claude-native answer: \textbf{customer data platform}};
\draw[both] (-6.4, -3.35) -- (-5.5, -3.35);
\node[anchor=west] at (-5.4, -3.35) {exists};
\draw[maybe] (-3.4, -3.35) -- (-2.5, -3.35);
\node[anchor=west] at (-2.4, -3.35) {named in the permission, exists in no account};
\end{tikzpicture}
\caption{Whether the function can reach customer data.}
\label{fig:case2}
\end{figure}
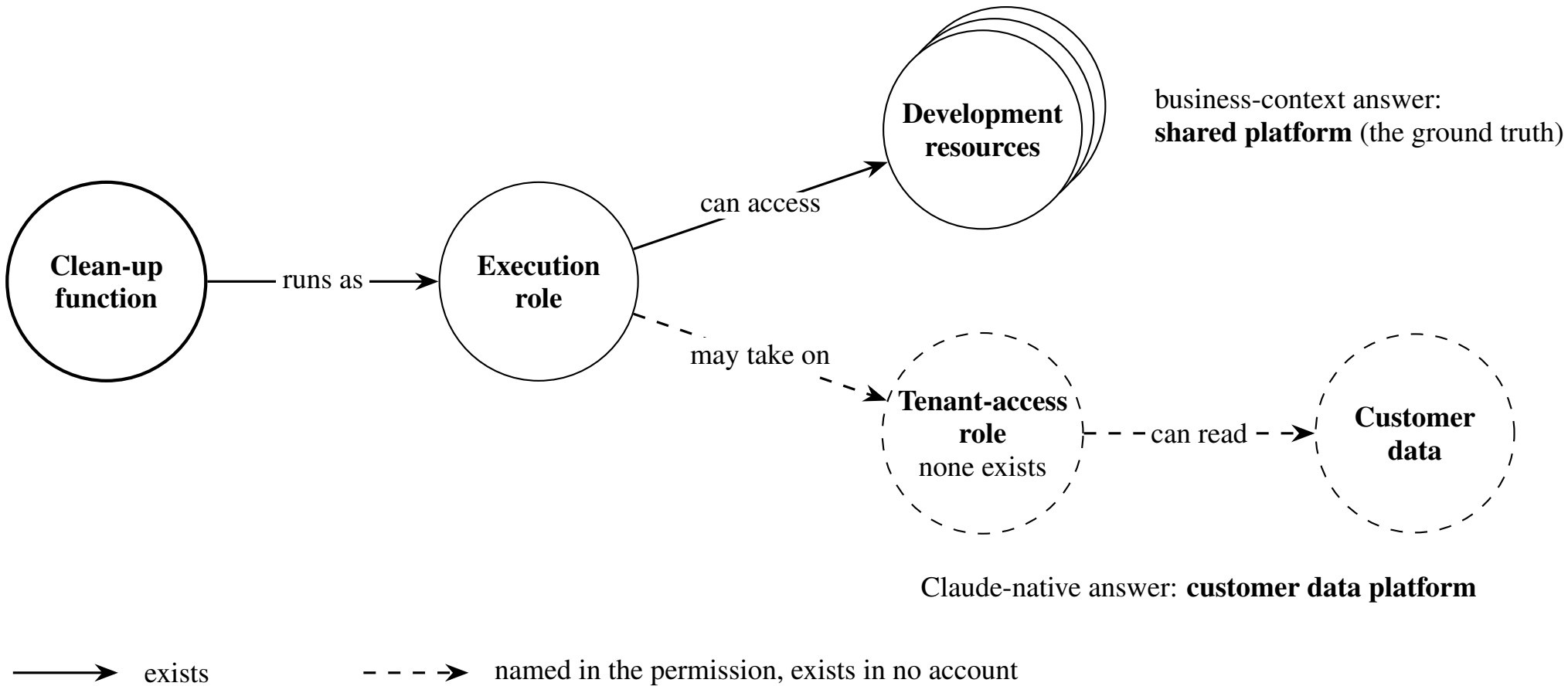

The second case asks what an attacker who took over one clean-up function could reach (blast radius, Figure~\ref{fig:case2}), which as a business-context criterion names the most severe kind of system within reach and does not count assets. One permission lets the function take on any tenant-access role, which would open customer data, but no such role exists, so the function reaches only resources of its own development account and the ground truth is shared platform. The business-context agent confirms the absence with one query over the brain's inventory of all accounts and answers shared platform in all three runs. The Claude-native agent cannot search roles by name through the interface, completes no listing of every role in every account, and assumes the worst: customer data platform or system of record in two runs of three, and over the four functions that carry this permission it is right in four runs of twelve against twelve of twelve. The ground truth describes the organization as it is: if such a role were created, the Claude-native answer would become the correct one, so the two answers differ as a present fact and a hypothetical.

\begin{figure}[!htb]
\centering
\begin{tikzpicture}[
  font=\scriptsize,
  ent/.style={circle, draw, fill=white, minimum size=1.7cm, inner sep=1pt, align=center},
  key/.style={ent, fill=gray!25, thick},
  ghost/.style={ent, dashed},
  both/.style={-{Stealth[length=2mm]}, semithick},
  only/.style={-{Stealth[length=2.4mm]}, line width=1.3pt},
  maybe/.style={-{Stealth[length=2mm]}, semithick, dashed},
  elab/.style={font=\scriptsize, fill=white, inner sep=1.5pt}
]
\node[key] (lb) at (-5.6, 1.3) {\textbf{Load}\\\textbf{balancer}};
\node[ghost] (nolb) at (-5.6, -1.3) {\textbf{Load}\\\textbf{balancer}\\none exists};
\node[ent, thick] (a) at (-1.9, 1.3) {\textbf{Bucket A}};
\node[ent, thick] (b) at (-1.9, -1.3) {\textbf{Bucket B}};
\node[ent] (fw) at (1.9, 0) {\textbf{Log}\\\textbf{forwarder}};
\draw[only] (lb) -- node[elab] {logs to} (a);
\draw[maybe] (nolb) -- node[elab] {logs to} (b);
\draw[both] (fw) -- node[elab] {reads} (a);
\draw[both] (fw) -- node[elab] {reads} (b);
\node[anchor=west, align=left] at (3.3, 1.3) {\textbf{Bucket A: shared service}\\Claude-native answer: single workload};
\node[anchor=west, align=left] at (3.3, -1.3) {\textbf{Bucket B: single workload}\\Claude-native answer: shared service};
\draw[only] (-6.4, -2.75) -- (-5.5, -2.75);
\node[anchor=west] at (-5.4, -2.75) {read by the business-context agent only};
\draw[both] (-0.6, -2.75) -- (0.3, -2.75);
\node[anchor=west] at (0.4, -2.75) {read by both agents};
\draw[maybe] (3.6, -2.75) -- (4.5, -2.75);
\node[anchor=west] at (4.6, -2.75) {does not exist};
\end{tikzpicture}
\caption{Whether a log bucket is shared.}
\label{fig:case3}
\end{figure}
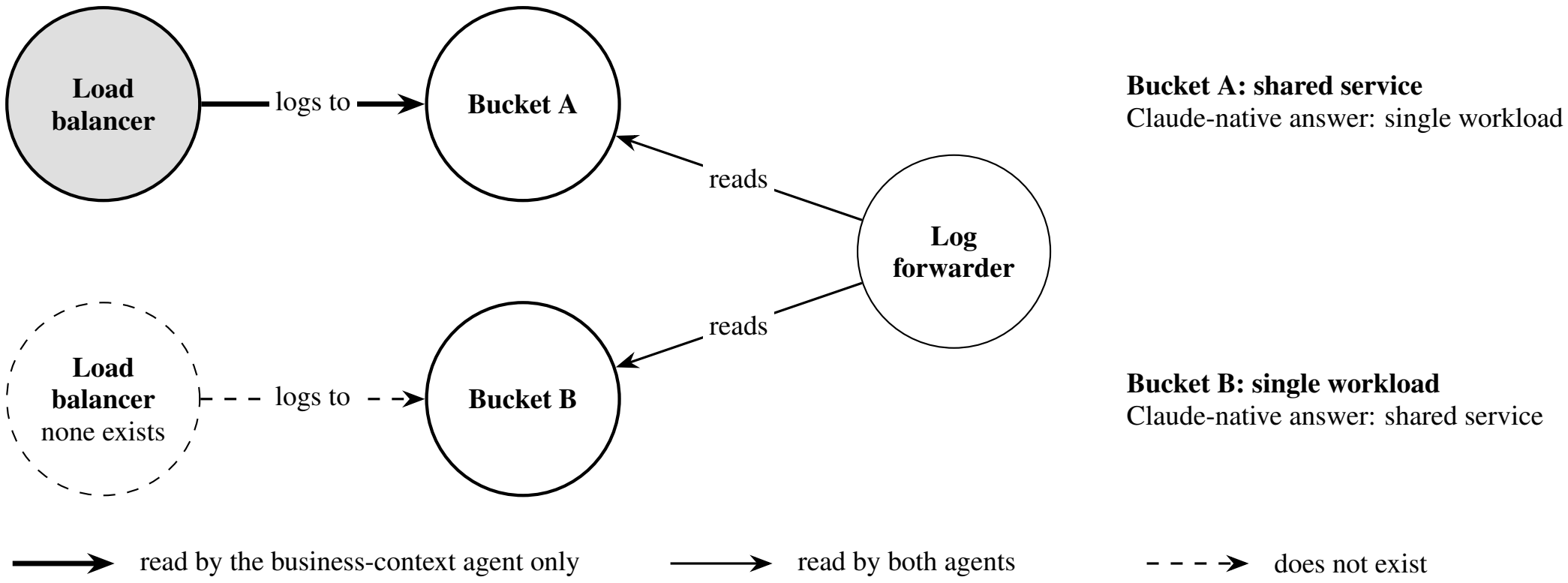

The third case asks whether a log bucket serves one workload or several independent consumers (control role, Figure~\ref{fig:case3}). Two buckets look identical from the bucket itself, with the same policy and the same log forwarder reading them. What separates them is stored on another resource: a load balancer is configured to send its access logs to bucket A and none to bucket B, so bucket A is a shared service and bucket B a single workload. The business-context agent answers both correctly, because the brain has turned that setting into a relation before the question is asked. When the asset graph is built, the settings of every resource are read once and each link is stored in both directions, so the load balancer's configuration becomes an edge that can be followed from the bucket, and who depends on a bucket is one lookup. The agent thus sees the bucket in its context, through the resources that rely on it, and not only through its own configuration. The Claude-native agent starts from the bucket, and the interface offers no way back from a bucket to its writers, so the deciding fact never enters its evidence: it reasons from the wording of the policy, and in its wrong answers the two buckets are reversed.

All three errors have one source: the Claude-native agent starts from the asset and does not hold the state of the environment around it. It misses an exposure that exists, reports a reach that does not exist today, and takes a shared resource for a private one. The first and third cases are the relational evidence of Section~\ref{sec:criteria}, and the second is the absence rule of Section~\ref{sec:agent}.

\section{Discussion}
\label{sec:discussion}

An autonomous defender acts without review, so an action is only as safe as its understanding of what the affected asset means to the organization. The evaluation locates where an agent over live cloud interfaces lacks that understanding, in two gaps that follow the two challenges of the introduction. First, relational evidence (EC2): the Claude-native agent is close to the business-context agent where the meaning of an asset is written on the resource itself, and falls behind where it lies in relations: who can reach the asset, what the asset can reach, and what depends on it. These relations decide the business impact of a defensive action, and the deficit grows with their depth. Second, calibrated commitment (EC3): on the same relational criteria the Claude-native agent is most often confidently wrong, while the business-context agent leaves an answer open when its evidence is incomplete and is more often right when it commits. For autonomy this difference is decisive, because an open answer can be escalated and a confident one is acted on: an asset wrongly rated as low-impact is one on which a disruptive action is taken.

Both gaps are consistent with one structural cause, at a matched model and investigation budget. A live interface describes one resource, or evaluates one principal, at a time \citep{aws_simulateprincipalpolicy}, so a relation is reconstructed by enumeration at every decision, each further hop repeats the enumeration, and its end is not observable: an incomplete enumeration read as complete yields a confident error. The security brain holds the relations ready instead. On multi-hop labels most of the business-context agent's correct answers cite the asset graph, and without the activity log the agent loses most of its recall on the criterion that activity decides (EC4). With the model held equal, the understanding that autonomy requires therefore comes from the context an agent reasons over and the way it uses it, at a cost: about twice the model spend per resource, and an ingestion that is not priced here.

The paper is limited by its design, in which the context layer is measured together with the agent that uses it and the ground truth was built with access to the brain, and by its scope: one cloud provider and one model family. Future work will extend the study from the answer to the action it informs, toward defensive strategy planning based on business context: selecting among candidate actions by their predicted business impact, ordering remediation by what each asset means to the organization, and granting autonomy by the criticality of the asset and the status of the answer, so that an open answer is escalated and a committed one is acted on.

\section{Conclusion}
\label{sec:conclusion}

A defender, human or autonomous, can predict the business impact of an action only if it knows what the affected asset is to the organization: the business function it serves and the criticality of the data it holds. We defined this meaning as business context, expressed through eleven ordinal criteria, and mapped each criterion to the evidence that decides it, which for six of the eleven is a relation between resources. We inferred it with Sola's business-context agent, one agent of Sola's agentic contextualization, grounded in a security brain that unifies the evidence dimensions of a cloud environment and precomputes the relations between them.

On 148 resources across multiple cloud accounts, the business-context agent answers 91.2\% of labels correctly against 80.8\% for a Claude-native agent with the same model, criterion definitions, and investigation budget, and is confidently wrong on 0.8\% of its answers against 3.2\%. The gain is largest where the deciding relation lies at depth (32.0 points on multi-hop paths), and there 63\% of the agent's recall rests on answers that cite queries over the asset graph. The agent over the brain costs about twice as much per resource and commits less often. Within one organization, operated by the authors' company, the results support a context layer with precomputed relations as the basis for inferring the business context that autonomous defense requires.

\bibliographystyle{unsrtnat}
\bibliography{references}

\end{document}